\documentclass[twocolumn]{aastex701}

\usepackage[T1]{fontenc} 
\usepackage[utf8]{inputenc} 
\usepackage{amssymb}
\usepackage{float}
\usepackage{placeins}
\usepackage{hyperref}
\usepackage{natbib}
\usepackage{amsmath}

\usepackage{booktabs}
\usepackage{multirow}
\usepackage{threeparttable}
\usepackage{xspace}
\newcommand{\planetname}{BD+05\,4868\,A\,b\xspace}
\newcommand{\starname}{BD+05\,4868\,A\xspace}
\newcommand{\systemname}{BD+05\,4868\xspace}

\newcommand{\black}{\color{black}}
\setcitestyle{notesep={ }}

\begin{document}

\title{The Disintegrating Planet \planetname:\\
Constraints on Planetary Mass, Companions, Escaping Gas, and Stellar Obliquity}

\correspondingauthor{Tait W.\ Oberg}
\email{to8551@princeton.edu}

\author[0009-0009-4824-1122]{Tait W.\ Oberg}
\affiliation{Department of Astrophysical Sciences, Princeton University, 4 Ivy Lane, Princeton, NJ 08540, USA}
\email{to8551@princeton.edu}

\author[0000-0001-9480-8526]{Juan I.\ Espinoza-Retamal}
\altaffiliation{51 Pegasi b Fellow}
\affiliation{Department of Astrophysical Sciences, Princeton University, 4 Ivy Lane, Princeton, NJ 08540, USA}
\email{jiespinozar@princeton.edu}

\author[0000-0003-2400-6960]{Marc Hon}
\affiliation{Department of Physics, National University of Singapore, 21 Lower Kent Ridge Road, Singapore 119077, Singapore}
\email{mtyhon@nus.edu.sg}

\author[0000-0002-4265-047X]{Joshua N.\ Winn}
\affiliation{Department of Astrophysical Sciences, Princeton University, 4 Ivy Lane, Princeton, NJ 08540, USA}
\email{jnwinn@princeton.edu}

\begin{abstract}

We present high-resolution optical spectroscopy of
\starname, the brightest known star with a disintegrating planet.
The star's brightness makes possible several forms of
spectroscopic characterization that have
been difficult for the other objects in this class.
From radial-velocity monitoring,
we place a \(5\sigma\) upper limit
of \(4.8\,M_\oplus\) on the planet's
mass.
We also identify a tentative 2.6-day signal
that, if planetary, corresponds to
a minimum mass of about \(5.4\,M_\oplus\)
and a near-2:1 commensurability
with the disintegrating planet.
During transits, the escaping dust cloud produces a Rossiter-McLaughlin anomaly, from which we infer a sky-projected obliquity of \(\lambda=-6\pm33^\circ\).
We search for transit-specific absorption in the Na\,\textsc{i} D doublet, the Ca\,\textsc{ii} near-infrared triplet, Fe\,\textsc{i} at 4377~\AA{}, Mg\,\textsc{i} at 4572~\AA{},
and O\,\textsc{i} at 7774~\AA{},
but detect no excess absorption.
\black{The nondetections of Na\,\textsc{i} and Ca\,\textsc{ii} are in tension with a simple
photoionization-limited
steady-state model
based on the previously estimated rate of dust emission.
A plausible explanation, though
not unique, is that
radiation pressure broadens the range of velocities in the gas,
hindering spectroscopic detection.}
\end{abstract}

\section{Introduction} 

Surveys for transiting planets have
revealed four systems with
periodic transit-like dimming events with
variable depths and asymmetric light curves:
KIC\,12557548\,b \citep{Rappaport2012}, 
KOI-2700\,b \citep{Rappaport2014},
K2-22\,b \citep{Sanchis-Ojeda2015},
and \planetname \citep{Hon2025}.
The prevailing interpretation is that the transiting objects
are hot, low-mass rocky bodies that shed
dusty material \citep{vanLieshout2018}. In this
``disintegrating planet'' scenario,
intense stellar irradiation heats the planet's
dayside and propels an outflow of rock vapor.
As the gas expands and cools, dust grains condense and drift away from the planet, producing the asymmetric and variable transit profiles
\citep{Rappaport2012, Perez-Becker2013}.

High-resolution spectroscopy offers several ways
to probe these unusual systems.
Radial-velocity monitoring can
constrain the planet's mass and the presence
of additional planets or stellar companions.
Spectroscopy during transits can reveal
the Rossiter-McLaughlin (RM) effect and
thereby constrain the orientation of the planet's
orbit relative to the star's equatorial plane.
Detecting absorption by outflowing gas can constrain
the composition of the escaping material and, by
extension, the planet.
Such measurements have been difficult because of
the faintness of the first three systems to have been discovered
($V \simeq 15.5$, 15.6, and 16.2).
Spectroscopy has been used to search for absorption by gas \citep[e.g.,][]{Ridden-Harper2019, Gaidos2019}, and exclude giant-planet companions,
but the faintness of the host stars has precluded mass constraints
relevant to rocky planets and detection of the RM effect.

The most recent discovery, \systemname,
has by far the brightest host star ($V=10.2$),
making it especially favorable for spectroscopy.
This system features a planet orbiting a K dwarf
with a period of 1.27 days, producing highly asymmetric
and variable transits with depths of $\approx0.8-2.0\%$.
Unlike the other known systems, it appears to have both trailing and leading dust tails.

Here, we present high-resolution optical spectroscopy of \starname. 
We obtained a dense time series of spectra
during each of two transits,
and gathered additional spectra over the course
of about a year.
We used these observations
to constrain the planet's mass and search
for additional companions,
measure the RM effect,
and search for transit-specific absorption associated with the escaping material.

\section{Observations}\label{sec:observations}

\begin{figure*}[t!]
    \centering
    \includegraphics[width=\linewidth]{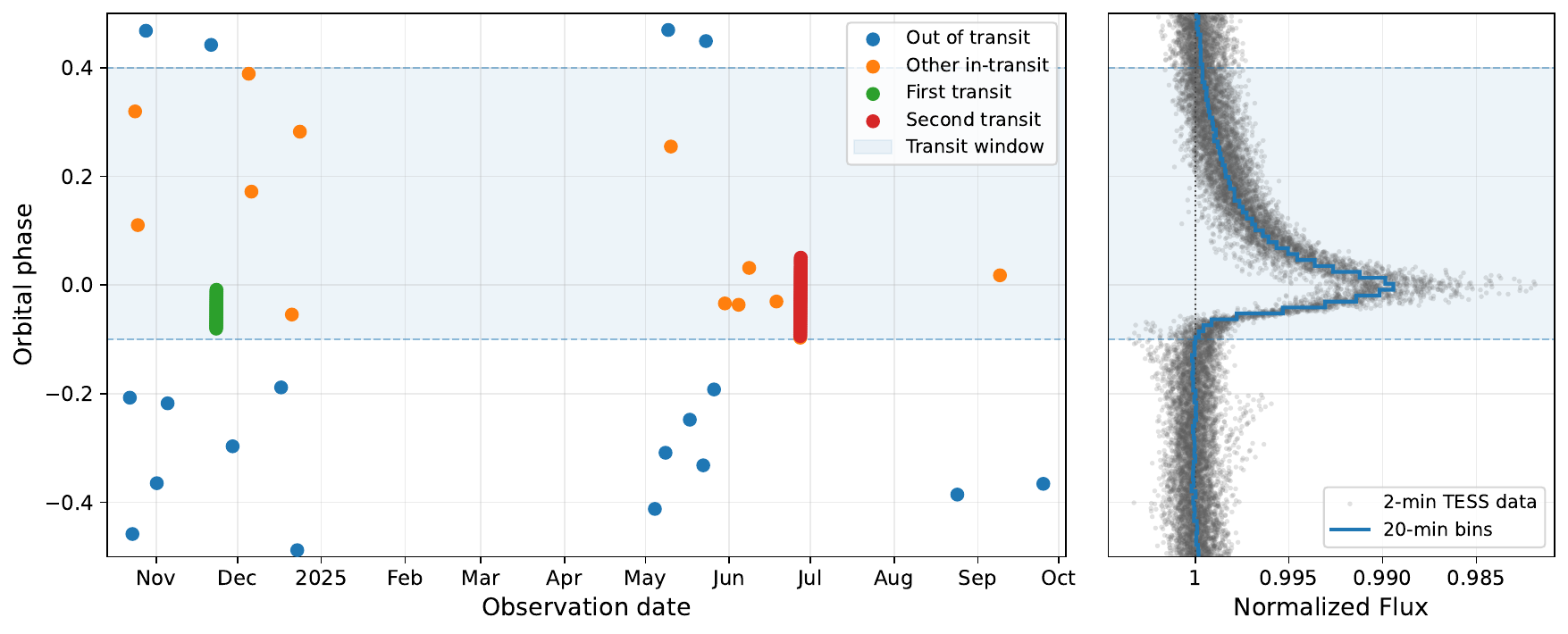}
    \caption{Dates and orbital phases of the NEID observations. The green and red
    vertical features are the densely sampled transit observations in November 2024 and June 2025. 
    The shaded region marks the adopted phase window ($-0.1$ to $+0.4$) used to classify spectra as in or out of transit when searching for
    transit-specific absorption (Section~\ref{sec:composition}).
    This region is where the flux deficit in the phase-folded mean TESS light curve (right) is at least 5\% below its peak value.}
    \label{fig:phase_plot}
\end{figure*}

We obtained 106 optical spectra of
\starname between 2024 October 22 and 2025 September 25 with the NEID Precision Radial Velocity Spectrometer \citep{Schwab2016} on the
WIYN 3.5~m telescope at Kitt Peak, Arizona.
NEID is an environmentally stabilized, fiber-fed, high-resolution echelle spectrograph covering 380--930~nm \citep{Stefansson2016,Robertson2019,Kanodia2018,Halverson2016}. 
All the spectra were acquired in high-resolution mode, with a resolving power of $R\approx120,\!000$.
The observations had three components:

\begin{enumerate}

\item {\bf Long-term monitoring:} We obtained
one spectrum on each of 31 nights chosen
on the basis of object observability and
without regard to orbital phase.
Exposure times ranged from 400 to 900~s.

\item {\bf Transit 1:} On 2024 November 23,
we obtained 25 consecutive 300~s exposures beginning just before the transit ingress and ending near the time of minimum light.

\item {\bf Transit 2:} On 2025 June 27, we 
obtained 50 consecutive 300~s exposures beginning about an hour before ingress
and extending beyond the time of minimum light.

\end{enumerate}
Figure~\ref{fig:phase_plot} shows
the times and orbital phases of the
observations, alongside the phase-folded TESS light curve.

The spectra were processed with version v1.4.1 of
the NEID data reduction pipeline \citep{Bender2022}, which performs image calibration, spectral extraction, wavelength calibration, barycentric correction, computation of cross-correlation functions (CCFs), and determination of radial velocities (RVs). The processed spectra have a median signal-to-noise ratio of about 35 per extracted pixel at 550~nm. The median RV uncertainty reported by the pipeline is 2.4~m~s$^{-1}$. The NEID RVs are available in Table~\ref{tab:rv}.

\begin{deluxetable}{ccc}[h!]
\tablecaption{RV measurements from NEID.\label{tab:rv}}
\tablehead{
   \colhead{BJD} & \colhead{RV (m/s)} & \colhead{$\sigma_{\rm RV}$ (m/s)}
}
\startdata
2460605.635696 & -25282.48 & 1.76 \\
2460606.588164 & -25285.77 & 1.38 \\
2460607.577608 & -25287.39 & 2.33 \\
\nodata & \nodata & \nodata \\
2460853.976294 & -25287.86 & 2.09 \\
2460911.932309 & -25289.42 & 2.97 \\
2460927.709238 & -25287.80 & 1.39 \\
\enddata
\tablecomments{This table is available in its entirety in machine-readable form in the online article. A portion is shown here for guidance regarding its form and content.}
\end{deluxetable}

\section{Radial Velocities}\label{sec:RVs}

\subsection{Mass constraint}
\label{subsec:mass}

\citet{Hon2025} used seven of the NEID RVs to constrain the mass of the disintegrating planet, obtaining a $5\sigma$ upper limit of $6.5\,M_{\oplus}$.
We revisited this constraint using our expanded RV dataset,
after excluding the RVs in the Transit 1 and Transit 2 sequences,
and two RVs that were strongly discrepant
with all the others. We modeled
the remaining 29 RVs using the
\texttt{juliet} package \citep{Espinoza2019}, which calls
functions from \texttt{radvel} \citep{Fulton2018}.
The model consisted of a sinusoidal function (a circular orbit) and a constant radial acceleration, $\dot{\gamma}(t-t_a)$, where $t_a=2460730.27$ (BJD) was chosen near the middle of the observing baseline to minimize parameter correlations. 
We adopted Gaussian priors on the orbital period and time of conjunction based on the ephemeris of \citet{Hon2025}\footnote{In the ephemeris
of \citet{Hon2025}, the reference
epoch is the time of minimum light, which
does not coincide with conjunction because of the asymmetric transit profile. 
We used their dust-tail model 
to convert the reported epoch
into the time of conjunction,
obtaining $t_{\rm c} = 2460556.2584$~BJD.
To account for the uncertainty in this
conversion, we adopted a Gaussian prior
on $t_{\rm c}$ with a one-hour standard
deviation.}, and
uniform priors on the RV semiamplitude (allowing both positive and negative
values), systemic velocity, RV jitter, and linear trend.
Posterior sampling was performed with \texttt{dynesty}'s dynamic nested sampler \citep{Speagle2020}.
The results are summarized in Table~\ref{tab:rv_fit}.

We found an RV semiamplitude of $K=-1.2\pm0.9$~m~s$^{-1}$,
consistent with no detectable
reflex motion from the planet.
The corresponding 5$\sigma$ upper limit is $K<3.5$~m s$^{-1}$.
Assuming a stellar mass of $0.70\pm0.02\,M_{\odot}$ as reported by \citet{Hon2025}, this implies a planet mass $M_{\rm p} < 4.8\,M_\oplus$.

A long-term RV trend was detected with
modest statistical significance:
$\dot{\gamma} = -4.6\pm1.8$~m~s$^{-1}$~yr$^{-1}$. As noted by \citet{Hon2025}, the K-dwarf planet host
has an M-dwarf companion at
a projected separation of $\approx130$~au.
\cite{Hon2025} inferred a semimajor axis of $185^{+97}_{-61}$ au
from the orbital constraints provided by the observed
difference in the two stars' proper motions.
This wide companion may be
at least partly responsible for the observed RV trend.

\begin{deluxetable*}{lcc}
\tablecaption{Summary of posteriors of the RV fit.\label{tab:rv_fit}}
\tablewidth{70pt}
\tablehead{Parameter & One-planet model & Two-planet model}
\startdata
\textbf{Disintegrating planet} & & \\
Orbital period, $P$ (days)  & $1.271869\pm0.000001$ & $1.271869\pm0.000001$ \\
Time of conjunction, $t_{\rm c}$ (BJD~$-$~2{,}457{,}000)  & $3556.25\pm0.04$ & $3556.26\pm0.04$ \\
RV semiamplitude, $K$ (m s$^{-1}$) & $-1.2\pm0.9$ ($<3.5$ at $5\sigma$) & $-0.3\pm0.7$ ($<2.5$ at $5\sigma$) \\
Eccentricity, $e$ & 0 (fixed) & 0 (fixed) \\
Mass, $M_{\rm p}$ ($M_\oplus$) & $<4.8$ at $5\sigma$& $<3.5$ at $5\sigma$ \\
\hline
\textbf{Companion} & & \\
Orbital period, $P$ (days)  & \nodata & $2.599\pm0.002$ \\
Time of conjunction, $t_{\rm c}$ (BJD~$-$~2{,}457{,}000)  & \nodata & $3606.45\pm0.10$ \\
RV semiamplitude, $K$ (m s$^{-1}$) & \nodata & $3.2\pm0.7$ \\
Eccentricity, $e$ & \nodata & 0 (fixed) \\
Minimum mass, $M_{\rm p}\sin{i}$ ($M_\oplus$) & \nodata & $5.4\pm1.2$ \\
\hline
\textbf{System/Instrumental} & & \\
RV offset, $\gamma_{\rm NEID}$ (m s$^{-1}$) & $-25286.1\pm0.6$ & $-25286.6\pm0.5$ \\
RV jitter, $\sigma_{\rm NEID}$ (m s$^{-1}$) & $2.3\pm0.6$ & $0.1^{+1.0}_{-0.1}$\\
RV slope, $\dot{\gamma}$ (m s$^{-1}$ yr$^{-1}$)  & $-4.6\pm1.8$ & $-5.1\pm1.5$ \\
\enddata
\end{deluxetable*}

\begin{figure*}[t!]
    \centering
    \includegraphics[width=\linewidth]{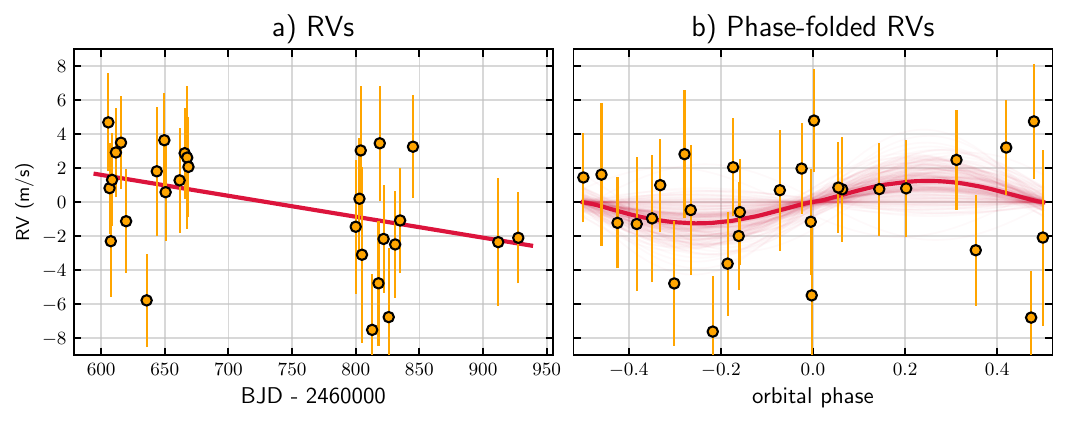}
    \caption{RVs of \starname. Panel (a) shows the RVs as a function of time, with the best-fit long-term RV trend shown in red. Panel (b) shows the RVs as a function
    of the orbital phase of the disintegrating planet, after subtracting the linear trend. The red line shows the best-fit sinusoidal model, and random posterior samples are shown in the background. The fitted RV semiamplitude is consistent with zero ($K=-1.2\pm0.9$~m~s$^{-1}$), indicating a non-detection of the planet-induced reflex motion.}
    \label{fig:RVs}
\end{figure*}

\subsection{Candidate 2.6-day RV signal}

\begin{figure*}[t!]
    \centering
    \includegraphics[width=\linewidth]{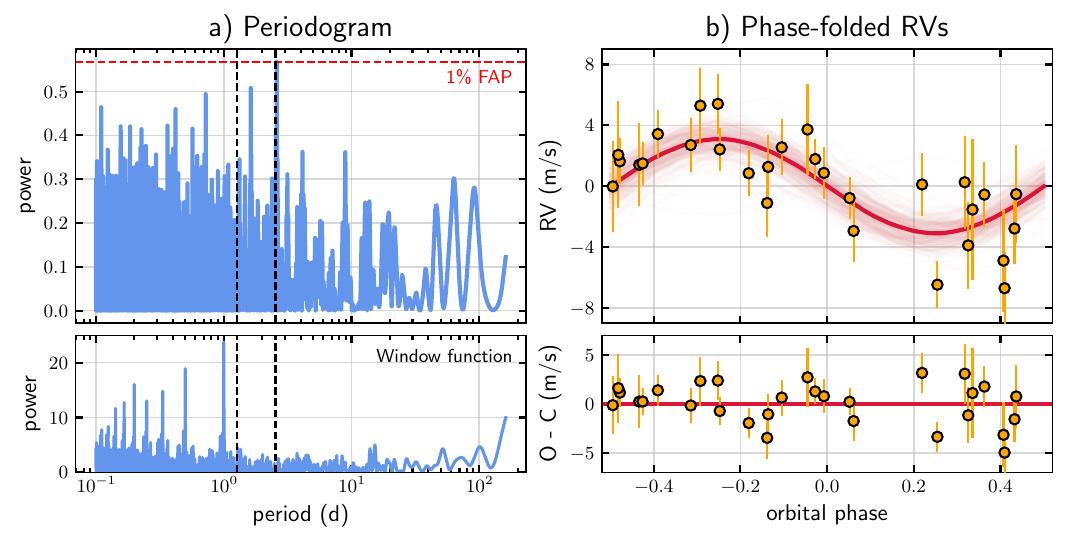}
    \caption{Tentative evidence for an additional periodic RV signal. Panel (a) shows the Lomb-Scargle periodogram of the RV measurements after removing the best-fitting linear trend. The vertical black lines mark the orbital period of the disintegrating planet and twice its orbital period. The horizontal red line indicates the 1\% false-alarm probability (FAP) level. The dominant peak lies just above twice the orbital period of the disintegrating planet. Panel (b) shows the RV measurements 
    as a function of the phase of the candidate 2.6-day signal. The red line shows the best-fit model, and random posterior samples are shown in the background.}
    \label{fig:planet2}
\end{figure*}

To search for additional periodicities, we subtracted the best-fit linear trend from the RVs
and computed a Lomb-Scargle periodogram,
shown in Figure~\ref{fig:planet2}. The strongest
peak occurs at $\approx2.6$~days, with a bootstrap
false-alarm probability (FAP) of $\sim1$\%.
The corresponding period ratio
relative to the disintegrating
planet is $P_2/P_b\approx 2.04$,
placing the two signals close to
the 2:1 commensurability.

Motivated by this peak, we repeated the RV analysis including a second sinusoidal signal. For the additional signal, we adopted a Gaussian prior
$P_2 = 2.59\pm 0.10$~days and uniform priors on the conjunction time and RV semiamplitude. The other model
components and priors were the same as in \S~\ref{subsec:mass}.
The fit gave $P_2 = 2.599\pm0.002$~days and $K_2 = 3.2\pm0.7$~m~s$^{-1}$.
If interpreted as a planetary companion, the signal corresponds to a minimum mass of $5.4\pm1.2\,M_{\oplus}$ and an orbital distance of $0.0328\pm0.0003$~au. Figure~\ref{fig:planet2} shows
the phase-folded RVs.

Including the second signal also reduces
the RV jitter from $2.3\pm0.6$~m~s$^{-1}$ to $0.1^{+1.0}_{-0.1}$~m~s$^{-1}$, consistent with zero. 
Thus, the candidate signal accounts for most
of the excess scatter between the data and the best-fit single-planet model.
Its inclusion tightens the $5\sigma$ upper limit on the RV semiamplitude of the disintegrating planet from $3.5$ to $2.5$~m~s$^{-1}$, corresponding to
$M_{\rm p} < 3.5\,M_{\oplus}$.
The candidate signal does not appear
to be caused by transit-related effects;
it remains in the
periodogram, albeit with a higher
FAP of 2\%, even after
excluding the RVs within the shaded transit window
in Figure~\ref{fig:phase_plot}.

To assess whether the 2.6-day peak is the result of aliasing, we computed the window function (lower left panel of Figure~\ref{fig:planet2}), which is dominated by daily sampling and its harmonics, with much weaker power at the frequencies that would be required to alias the known planet's signal into a $2.6$-day signal. 
To test further whether the 2.6-day signal could be an alias of the disintegrating planet's orbital period, we created synthetic RV datasets using the actual observing times and injecting a sinusoidal signal with $P=1.271869$~d, $K=3.5~{\rm m\,s^{-1}}$ (the $5\sigma$ upper limit derived above) and a phase fixed by the observed conjunction time. We added independent Gaussian noise, with standard deviations equal to the actual RV uncertainties. We repeated the detrending and periodogram analysis on each dataset. Out of 50{,}000 simulations, none produced a 2.5--2.7 d peak as strong as the observed one. We therefore find no evidence that the 2.6-day peak is a sampling alias of a signal at the known planet period.

Assuming the 2.6-day signal is due to a real planet, we investigated whether it produces
detectable transit-timing variations (TTVs)
of the disintegrating planet.
As described in detail in Appendix~\ref{app:TTV},
we measured the times of 28 transits observed by TESS. The data are consistent with a constant period, with timing residuals
that have an RMS scatter of 8.5~min
and no obvious coherent pattern.
To estimate the order of magnitude
of the expected TTV signal produced by
the 2.6-day planet,
we used the analytic expression of \citet{Lithwick_2012}
that assumes
a pair of low-mass planets orbiting near a 2:1 mean-motion resonance. Adopting the RV best-fit period and minimum mass and assuming negligible free eccentricity, the predicted 
TTV amplitude is of order 0.45 min,
which would be well below
detectability.
We conclude that
the timing data cannot be used
to confirm or reject the RV detection
of a second planet.

\black{We acknowledge that the FAP of the 2.6-day signal is too high to represent a secure detection,
and even if it is real, the origin of this periodic signal remains uncertain.
However, the proximity to the 2:1 period commensurability of the disintegrating planet
makes this candidate signal more intriguing
than a signal with an unrelated period.
Additional RV observations will be required to determine whether it is produced by a planetary companion.}

\subsection{Rossiter-McLaughlin effect}

\begin{figure*}
    \centering
    \includegraphics[width=\linewidth]{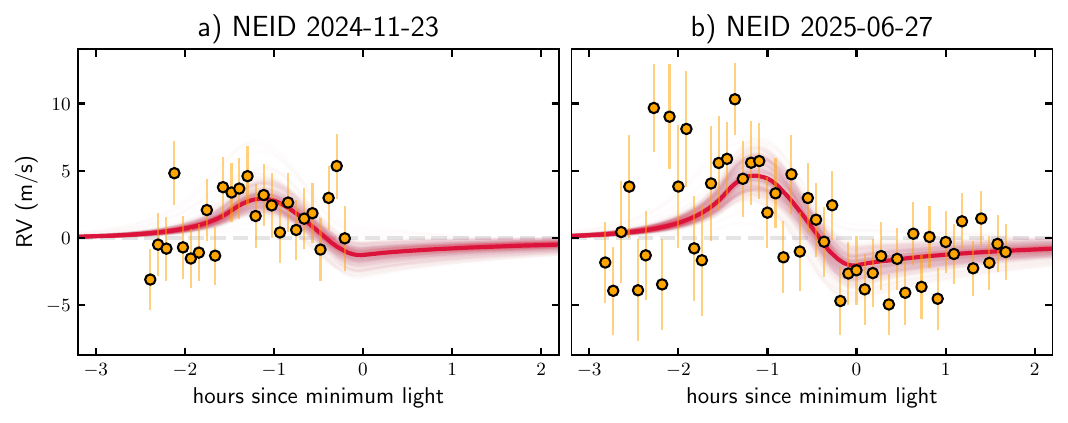}
    \caption{RVs of BD+05\,4868~A obtained with the NEID spectrograph during the transits of the planet (orange). Panel (a) shows the velocities obtained on 2024 November 23, and panel (b) shows those obtained on 2025 June 27. In both cases, the best-fit model is shown as a red line, with random models from the posteriors in the background.}
    \label{fig:RM}
\end{figure*}

Figure~\ref{fig:RM} shows the RV observations
obtained during the two transits.
The RVs from the first and second nights
have RMS variations of 2.24 and 
3.99\,${\rm m\,s^{-1}}$, respectively, compared with RMS values of 2.98 and 2.06\,${\rm m\,s^{-1}}$ for the residuals of the one- and two-planet fits to the out-of-transit data. By this metric, the second transit dataset 
shows excess RV variability.
Moreover, the pattern of
variation observed in the second transit -- a rise
prior to minimum light, and a decrease afterward --
is consistent with the RM
anomaly due to a well-aligned
transiting body. This motivated us to fit
the RVs with an RM model.

Modeling
the RM effect has become a standard technique
for constraining stellar obliquities in exoplanet
systems \citep[e.g.,][]{Triaud2018,Albrecht2022},
but in this case a nonstandard RM model is needed
to account for the extended distribution
of the obscuring material and the variable
transit depth.
Our model is based on the
spatial profile of the dust model presented by \citet{Hon2025}. The dust model describes the tails as sources of opacity that decline with distance
from the planet. Because the model specifies the dust distribution only along
the orbital direction,
we extend it to two dimensions by introducing a Gaussian vertical profile
perpendicular to the transit chord.
See Appendix~\ref{app:rm_model} for details.
The free parameters in the model are
the sky-projected obliquity ($\lambda$),
the projected rotation velocity ($v\sin{i_\star}$),
an overall dust-opacity amplitude for the second night ($A_{\rm dust,2}$),
the opacity ratio between the two transits ($f = A_{\rm dust,1} / A_{\rm dust,2}$), and an independent RV offset for each night.

To assess the detection of the RM effect, we
fitted the two transit datasets
jointly and compared the RM model with a null model 
consisting of a linear function of time for each transit sequence.
The RM model has $\chi^2 = 71.9$ with 69 degrees of freedom,
and the null model has $\chi^2 = 96.9$ with 71 degrees
of freedom. The RM model is favored by $\Delta\ln Z=13.84$, corresponding to a Bayes factor of approximately $10^6$. Thus, the data provide strong evidence for a transit-associated RV anomaly, and the anomaly is consistent
with the RM effect.

We obtained the parameter uncertainties using
\texttt{dynesty}'s dynamic nested sampler \citep{Speagle2020}.
Because transit depths
have been observed to vary by no more than a factor of 2,
we adopted a uniform prior on $f$ between 0.5 and 2.
The prior on $A_{\rm dust,2}$ was log-uniform between $10^{-3}$ and $10^3$.
The remaining orbital and dust-tail parameters were fixed
at the values reported in Tables 2 and 3 of \citet{Hon2025}.
We adopted a uniform prior on $\lambda$ between $-180^\circ$ and $180^\circ$
and a uniform prior on $v\sin i_\star$ between 0 and 3 km~s$^{-1}$, based on the upper limit reported by \citet{Hon2025}.
Although limb darkening has a minor effect on the model,
for concreteness we adopted a quadratic law with fixed
coefficients $u_1=0.74$ and $u_2=0.06$.\footnote{Calculated
with \texttt{JKTLD} \citep{Southworth2015} from the tables of \citet{Claret2000}, using stellar parameters from \citet{Hon2025} and the Johnson $V$ band as a representative optical bandpass.}
The results for the key parameters were
$v\sin i_\star = 1.5 \pm 1.0~{\rm km~s}^{-1}$
and $\lambda = -6^\circ \pm 33^\circ$,
consistent with spin-orbit alignment, and disfavoring a strongly misaligned
or retrograde orbit. 
Figure~\ref{fig:RM} shows the best-fit model.

\section{Compositional Constraints}\label{sec:composition}

\begin{figure*}
    \centering
    \includegraphics[width=\linewidth]{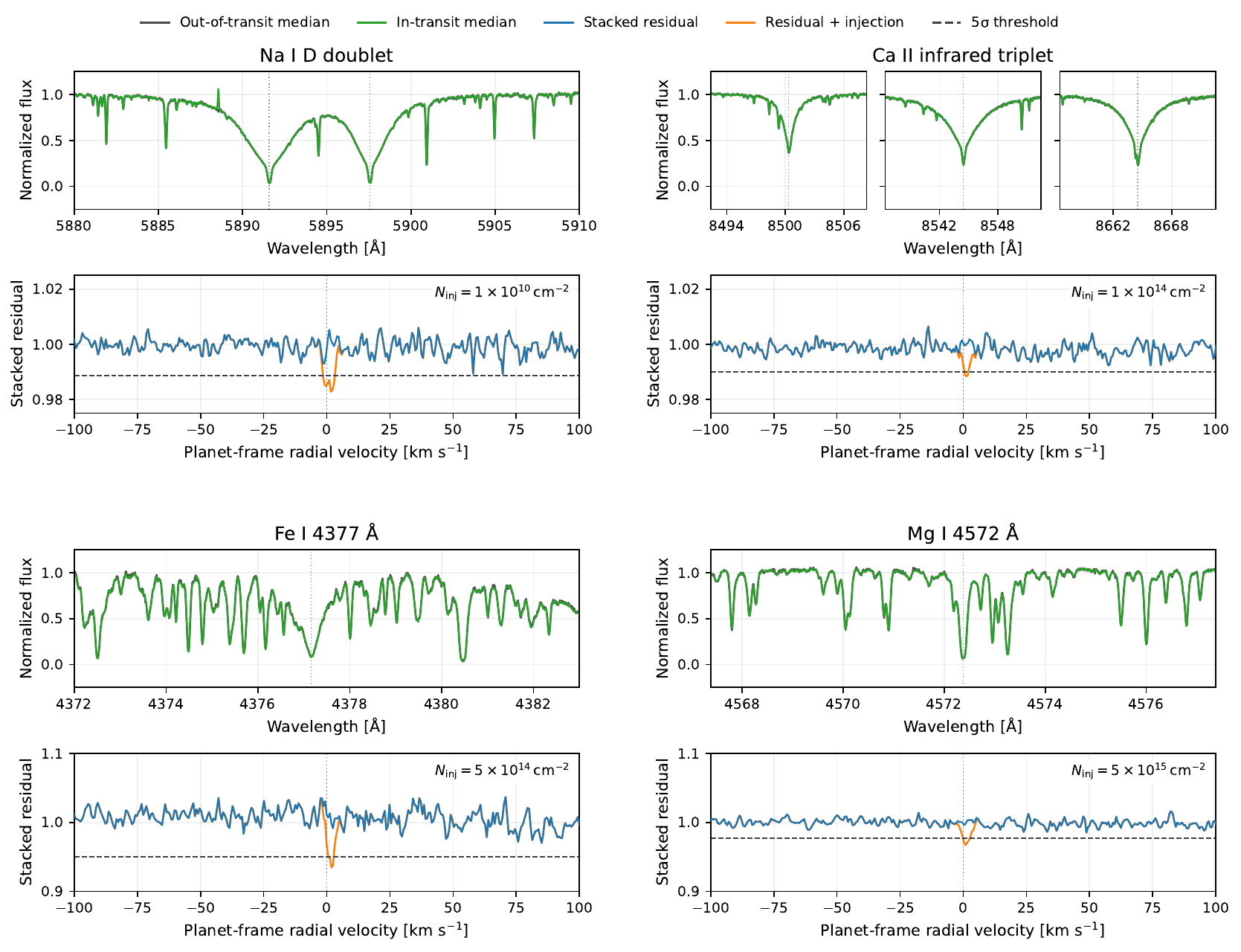}
    \caption{NEID spectra and planet-frame stacked residuals for the Na\,\textsc{i} D doublet, the Ca\,\textsc{ii} infrared triplet, Fe\,\textsc{i} at 4377~\AA{}, and Mg\,\textsc{i} at 4572~\AA{}. The upper panels show median continuum-normalized out-of-transit (gray) and in-transit (green) spectra in the stellar rest frame. The lower panels show the observed residual stacks (blue) and the stacks obtained after injecting synthetic absorption at the indicated column densities $N_{\mathrm{inj}}$ (orange). The two transit nights contribute equally to each residual stack. Vertical dotted lines mark the adopted rest wavelengths in the upper panels and zero planet-frame velocity in the lower panels. Horizontal dashed lines mark the $5\sigma$ absorption thresholds estimated from the scatter in the off-line residuals.}
    \label{fig:residuals}
\end{figure*}

\subsection{Search for transit absorption}

\begin{table*}
\centering
\caption{Atomic parameters and adopted column densities for the transitions
included in the injection--recovery analysis.}
\label{tab:atomic_line_parameters}

\begin{threeparttable}

\setlength{\tabcolsep}{5pt}
\renewcommand{\arraystretch}{1.15}

\begin{tabular}{lcccccccc}
\toprule
Species &
$\lambda_{0}$ (\AA) &
$f_{lu}$ &
$\Gamma$ (s$^{-1}$) &
$x_{l}$ &
$D_{\mathrm{max}}$ (\%) &
$N_{\mathrm{inj}}$ (cm$^{-2}$) &
$t_{\mathrm{ph}}$ (hr) &
$Q$ \\
\midrule

\multirow{2}{*}{Na\,I}
& 5891.583
& 0.641
& $6.16\times10^{7}$
& $\sim 1$
& \multirow{2}{*}{2.3}
& \multirow{2}{*}{$1.00\times10^{10}$}
& \multirow{2}{*}{1.194}
& \multirow{2}{*}{$1.4\times10^{-5}$} \\

& 5897.558
& 0.320
& $6.14\times10^{7}$
& $\sim 1$
&
&
&
& \\

\addlinespace

\multirow{3}{*}{Ca\,II}
& 8500.35
& 0.012
& $1.5801\times10^{8}$
& $2.46\times10^{-4}$
& \multirow{3}{*}{1.7}
& \multirow{3}{*}{$1.00\times10^{14}$}
& \multirow{3}{*}{2.465}
& \multirow{3}{*}{0.059} \\

& 8544.44
& 0.072
& $1.5801\times10^{8}$
& $4.15\times10^{-4}$
&
&
&
& \\

& 8664.52
& 0.0597
& $1.5060\times10^{8}$
& $2.46\times10^{-4}$
&
&
&
& \\

\addlinespace

Fe\,I
& 4377.159
& $1.03\times10^{-4}$
& $1.27\times10^{5}$
& 0.477
& 12
& $5.00\times10^{14}$
& 0.080
& 11 \\

\addlinespace

Mg\,I
& 4572.3767
& $2.38\times10^{-6}$
& $2.54\times10^{2}$
& $\sim 1$
& 3.3
& $5.00\times10^{15}$
& 0.509
& 14 \\

\bottomrule
\end{tabular}

\begin{tablenotes}
\item
$\lambda_{0}$ is the vacuum line-center wavelength, $f_{lu}$ is the absorption oscillator strength, $\Gamma$ is the total radiative damping coefficient, and $x_l$ is the fraction of atoms or ions occupying the lower level of the transition. $D_{\mathrm{max}}$ is the peak absorption depth of the strongest transition in the final broadened injection model evaluated at $N_{\mathrm{inj}}$. The photoionization lifetime $t_{\mathrm{ph}}$ is evaluated using the adopted stellar radiation field. $N_{\mathrm{inj}}$ is the total column density used for the injected absorption model. $Q$ is the $5\sigma$ sensitivity of the stacking analysis, expressed as a fraction of the expected photoionization-limited steady-state mass of the observed species, assuming terrestrial crustal abundances. 
\end{tablenotes}

\end{threeparttable}
\end{table*}

To decide where to search the spectra for tracers of the escaping gas, we considered transitions of Ca, Mg, Fe, Na, and Si, the five elements most frequently detected in polluted white dwarfs \citep[e.g.,][]{Williams_2024}. We ranked the transitions from the neutral, singly ionized, and doubly ionized states of each element using a simple model that combined line strength, the local signal-to-noise ratio in the NEID spectra, and the column density in the absorbing level estimated from a steady-state outflow model. The highest-scoring transitions of Na, Ca, Fe, and Mg all scored well above the best Si transition. We therefore searched for absorption in the Na\,\textsc{i} D doublet, the Ca\,\textsc{ii} near-infrared triplet, Fe\,\textsc{i} at 4377~\AA{}, and Mg\,\textsc{i} at 4572~\AA{}.
The adopted vacuum rest wavelengths are listed in Table~\ref{tab:atomic_line_parameters} \citep{NIST_ASD}.
Our analysis followed the general approach of \citet{Ridden-Harper2019}.

For each spectral region, we divided the extracted spectra 
by the corresponding NEID blaze function and telluric model,
shifted them into the stellar rest frame, and normalized the local continuum to unity. The median in-transit and out-of-transit profiles are shown in the top half of each quadrant in Figure \ref{fig:residuals}.
We then masked cosmic rays, poorly corrected telluric features, and the deepest portions of the stellar line cores, where the low flux leads to
high photon noise and structured residuals.
We constructed a reference stellar spectrum by averaging the cleaned,
normalized, out-of-transit spectra.
Dividing each in-transit spectrum by the template removed
the stationary stellar spectrum and produced residual spectra.

Next, we shifted each residual spectrum into the planet
frame and averaged the residuals over each transit. In the adopted circular-orbit
model, the planet's line-of-sight velocity varies by
$\pm27.4~\mathrm{km\,s^{-1}}$ throughout
a transit.
We chose to perform planet-frame stacking based on two considerations.
First, \citet{Hon2025} estimated a wind speed below
$1~\mathrm{km\,s^{-1}}$ near the Hill sphere in their thermal-wind
scenario; thus, in this model, freshly launched gas would have a line-of-sight
velocity close to that of the planet.
Second, in their dust-tail model,
the extinction is greatest near the planet, and the sublimating grains could
provide an additional source of gas.

For each multiplet species, we additionally combined the individual
lines using weights proportional to their oscillator strengths.
Finally, we transformed the spectrum in each line
region into velocity units and interpolated the residuals onto a common velocity grid. The residuals are shown in blue in Figure \ref{fig:residuals}.

\subsection{Column-density limits}

The final planet-frame stacked residuals appeared random,
showing no significant transit-specific 
excess absorption.
To quantify the sensitivity of our search,
we performed injection-recovery tests,
again following the general approach
of \citet{Ridden-Harper2019}. We generated synthetic absorption lines for a range of
column densities, injected them into the spectra, and
repeated the procedure described above.
The adopted atomic parameters are given in Table \ref{tab:atomic_line_parameters}. 

For each trial column density $N_s$,
we calculated the optical-depth profile
\begin{equation}
\tau_s(\lambda) =
\sum_i
\frac{\pi e^2}{m_e c}
f_i\,\lambda_i\,
x_{l,i}\,N_s\,
\phi_{v,i}\!\left[v_i(\lambda)\right],
\end{equation}
where 
$v_i(\lambda) = c\,(\lambda-\lambda_i)/\lambda_i$,
$f_i$ is the oscillator strength,
\(x_{l,i}\) is the fraction of atoms/ions in the lower level of transition \(i\), 
and \(\phi_{v,i}(v)\) is a normalized Voigt profile.
We adopted a thermal Gaussian width,
$\sigma_v=\sqrt{k_{\mathrm B}T/m_s}$
with $T=1820$~K,
and calculated the
natural broadening from the
radiative damping coefficients in Table~\ref{tab:atomic_line_parameters}.

For the Na\,\textsc{i} D doublet and the Mg\,\textsc{i} 4572~\AA\ line, since the absorbing lower level is the ground state, we assumed
$x_l \approx 1$.
For the Fe\,\textsc{i} 4377~\AA\ line, the lower level is one of the five fine-structure levels of the ground term. We estimated its population fraction from a Boltzmann distribution among the fine-structure levels at the assumed substellar equilibrium temperature of \(T=1820~\mathrm{K}\). 
The Ca\,\textsc{ii} infrared triplet originates from
the metastable \(3d\,{}^2D\) levels.
We estimated their populations using an optically-thin,
collisionless radiative statistical-equilibrium calculation using 
the stellar radiation field 
(see Appendix \ref{app:ca_population}).
This gave
\(x_l=2.46\times10^{-4}\) for the
8500 and 8664~\AA\ lines
and \(4.15\times10^{-4}\) for the 8544~\AA\ line.
These values should be regarded as approximate
because the calculation neglects collisions
and radiative-transfer effects. 

We converted the optical depth into a transmission
spectrum, $T_s(\lambda) = \exp\!\left[-\tau_s(\lambda)\right]$,
and accounted for two additional sources of broadening.
First, we averaged the model over the changing planetary radial
velocity during each 300~s exposure. Second,
we convolved it with a Gaussian instrumental profile
corresponding to NEID's resolving power.
We then multiplied this model into each observed spectrum
at the predicted wavelength of the planetary signal and processed
the synthetic data in the same manner as the original data.
Each injected transmission spectrum therefore accounted for intrinsic broadening, exposure-time Doppler smearing, finite instrumental resolution, and the fraction of the species occupying the lower level of each transition.

To assess signal recovery, we estimated the root-mean-square (rms) noise
level in two velocity intervals
away from the expected signal ($-250$ to $-50$~km\,s$^{-1}$ and
$50$ to $250$~km\,s$^{-1}$). We measured the recovered absorption depth
as the difference between the median off-line continuum and the minimum
stacked residual within $\pm50~\mathrm{km\,s^{-1}}$ of the expected line center. The ratio of this depth to the off-line rms defined the detection
significance.
Applying this procedure jointly to both transit datasets, we found
$5\sigma$ detection thresholds of $N_{\mathrm{Na\,I}} \approx 10^{10}$,
$N_{\mathrm{Ca\,II}} \approx 10^{14}$,
$N_{\mathrm{Fe\,I}} \approx 5\times10^{14}$, and
$N_{\mathrm{Mg\,I}} \approx 5\times10^{15}$, all in $\mathrm{cm}^{-2}$.
These thresholds refer to the total column density of each species.
The injection model accounts for the fact that only a fraction of Ca\,\textsc{ii} ions
and Fe\,\textsc{i} atoms occupy the absorbing lower levels. The injected signals are shown in orange in Figure \ref{fig:residuals}.

\subsection{Implications for mass-loss rate}

We wanted to compare the
detection thresholds
with the amount of gas expected to lie
in front of the star,
given the dust mass-loss rate of $2\times10^{12}\,\mathrm{g\,s^{-1}}$ inferred
by \citet{Hon2025}.
This comparison necessarily
depends on the assumed geometry and velocity distribution of the escaping gas.
For simplicity, we assumed
the absorbing gas is in a
steady state, with losses from photoionization
balanced by replenishment from newly escaping material.
We further assumed that the escaping gas remains projected in front of the stellar disk and within the velocity range probed by 
our search until it is photoionized.
Thus, the constraints described below apply specifically to the component of the escaping gas satisfying these assumptions.

Following \citet{Ridden-Harper2019},
we converted each disk-averaged column-density
threshold into an instantaneous mass,
$M_s \approx \pi R_\star^2 N_s m_s$,
where \(N_s\) and \(m_s\) are
the column density and atomic mass
of species $s$.
In a steady state, the corresponding 
replenishment rate from the planet
is $\dot{M}_s = M_s/t_{{\rm ph},s}$,
where $t_{{\rm ph},s}$ is the photoionization lifetime.
We calculated these lifetimes 
using the cross sections of
\citet{Verner1996} and the MUSCLES spectral energy distribution of HAT-P-12 as a proxy for \starname, since the two stars have similar effective temperatures \citep{france_2016,youngblood_2016,P_loyd_2016}. 
The resulting lifetimes are listed in Table~\ref{tab:atomic_line_parameters}.

To compare these replenishment rates with the dusty-outflow model,
we adopted terrestrial crustal abundances \citep[Table~10]{RudnickGao_2014} and
defined $Q_s=\dot{M}_s/({X_s\dot{M}_{\mathrm{dust}}})$,
where \(X_s\) is the mass fraction of the corresponding element.
Thus, \(Q_s\) is the ratio between the replenishment rate corresponding to
our detection threshold and the elemental mass flux expected
from the proposed dust-loss rate.
We treated Ca\,\textsc{ii} as the primary observable reservoir
of calcium because neutral Ca should be rapidly photoionized.

The resulting values of $Q$ are well below unity for Na\,\textsc{i}
($Q_{\rm Na} = 1.4\times10^{-5}$) and Ca\,\textsc{ii}
($Q_{\rm Ca} = 0.059$), and above unity for Fe\,\textsc{i} ($Q_{\rm Fe} = 11$) and
Mg\,\textsc{i} ($Q_{\rm Mg} = 14$). Under the model's assumptions, the predicted column densities of Fe\,\textsc{i} and Mg\,\textsc{i} fall below our detection
thresholds, while Na\,\textsc{i} and Ca\,\textsc{ii}
should have been detectable. 
Thus, the nondetections of Na\,\textsc{i} and Ca\,\textsc{ii} imply that at least one of the assumptions
is incorrect.
The distribution of gas might not be well
described by a steady-state model, or
the ionization balance may differ
from our simple photoionization model.
The gas 
might also be accelerated away from the planet-frame
velocity, dispersed over a larger area than the stellar
disk, or depleted
in Na and Ca relative to crustal abundances.

Additionally, if erosion has exposed the planet's mantle, the outflow may reflect a
mantle-like composition. On Earth, the Na and Mg mass fractions differ
by nearly an order of magnitude between the bulk continental crust and
the primitive mantle \citep{RudnickGao_2014,McDonoughSun_1995}.
Holding the other model parameters fixed, adopting the mantle abundances
gives $Q_{\rm Na} \simeq 1.2\times10^{-4}$ and $Q_{\rm Mg} \simeq 1.7$.
The model therefore still predicts a detectable Na\,\textsc{i} signal,
and a predicted Mg\,\textsc{i} column below our detection threshold.

\subsection{Acceleration of the escaping gas}
\label{sec:acceleration}

One possible explanation for the Na\,\textsc{i} and Ca~\textsc{ii} nondetections is that radiation pressure
accelerates the atoms and ions, spreading their absorption
over a broader velocity range and reducing its detectability.
Following \citet{Ridden-Harper2019},
we assessed the importance of this effect by
comparison with the neutral-sodium tail of comet Hale-Bopp,
where Na\,\textsc{i} atoms were observed to reach heliocentric radial velocities of $80$--$220~\mathrm{km\,s^{-1}}$ \citep{Cremonese1997}.
As a simple scaling,
we assumed the velocity acquired from
radiation pressure
is proportional to the incident flux multiplied by the
photoionization lifetime, giving
\begin{equation}
\frac{v_{\mathrm{Na\,I},\star}}{v_{\mathrm{Na\,I},\odot}}
\sim 319
\left(\frac{4.3\times10^{3}}
           {1.9\times10^{5}}\right)
\approx 7.
\end{equation}
Here, 319 is the ratio of incident fluxes between \planetname
and Hale-Bopp, and the factor in parentheses is the ratio
of photoionization lifetimes.
This order-of-magnitude estimate
suggests that Na~\textsc{i} could reach velocities
of several hundred $\mathrm{km\,s^{-1}}$ before being photoionized.

Ca~\textsc{ii} should experience
weaker radiation pressure,
although its longer photoionization lifetime partly compensates;
the same scaling gives velocities a
few tenths as large as for Na~\textsc{i} \citep{Shestakova_2015}.
In addition, because Ca~\textsc{ii} is ionized,
its motion may be affected by the stellar
wind and magnetic field \citep{Ridden-Harper2019}.
Thus, substantial amounts of Na and Ca could be present
without producing detectable, narrow absorption features near
the planet-frame velocity.

\subsection{Search for O\,\textsc{i} absorption}

\citet{walker_2026} recently reported an
unresolved in-transit absorption
feature near the O\,\textsc{i} triplet at 7774~\AA{}
in low-resolution spectra ($R \simeq 600$).
They measured an equivalent width of $\approx$1.4~\AA{} and
a peak depth of approximately 9\%. They interpreted the
feature as absorption
from an oxygen-bearing outflow, while noting stellar
variability as an alternative explanation.
An absorption feature with the reported equivalent width
would generally be expected to leave a conspicuous signature in high-resolution spectra.

We examined the same region in our
NEID spectra ($R \simeq 120{,}000$)
and found no significant in-transit excess absorption
associated with the O\,\textsc{i} triplet.
For a direct comparison with \cite{walker_2026}, we smoothed each NEID spectrum to $R \simeq 600$ with a Gaussian kernel of FWHM $\lambda/R \simeq 13$\,\AA\ at 7774\,\AA. We continuum-normalized each spectrum, averaged both the in-transit and out-of-transit spectra in the stellar rest frame, and divided the in-transit mean by the out-of-transit mean. We took $\sigma$ to be the RMS deviation from a
linear function fitted to both off-line windows.
The $5\sigma$ sensitivity threshold was approximately 0.2\%.
A feature as deep as 9\% would have easily been detected. We therefore conclude that absorption of the reported strength was not present during our NEID observations.
Unless the O\,\textsc{i} absorption depth
varies by a factor of $\sim$50
from transit to transit, the
previously reported feature seems likely to have a non-planetary origin.

\section{Summary}\label{sec:summary}

The brightness of \starname made it
possible to apply several
standard tools of exoplanet characterization to a class of objects for which such measurements have generally been difficult. NEID high-resolution
spectroscopy provided constraints on the planet's mass, the stellar
obliquity, and the escaping gas:
\begin{itemize}

\item Radial-velocity monitoring placed a \(5\sigma\) upper limit
of \(4.8\,M_\oplus\) on the mass of
the disintegrating planet.

\item A candidate RV signal emerged with
\(K=3.2\pm0.7~{\rm m~s^{-1}}\) and
\(P=2.599\pm0.002\) d, close to the
2:1 commensurability with the disintegrating planet.
If planetary, the signal implies a minimum mass of $\approx$5.4\,$M_\oplus$. 
Further monitoring is warranted to investigate this signal.

\item Modeling the RM anomaly that was observed in two transits, based on the dust-tail geometry inferred from the TESS photometry, gave a sky-projected obliquity of \(\lambda=-6\pm33^\circ\).

\item We placed an upper limit on transit-specific
absorption by O\,\textsc{i} that rules out a signal as large as
reported by \cite{walker_2026}.

\item No transit-specific absorption from
Na\,\textsc{i}, Ca\,\textsc{ii}, Fe\,\textsc{i}, or Mg\,\textsc{i} was detected.
Under a simple steady-state model in which escaping gas
remains projected against the stellar disk and near the planet's velocity until photoionization, Na\,\textsc{i} and Ca\,\textsc{ii} should have been detectable
given the dust mass-loss rate inferred from the light curve.
Radiation pressure could be broadening the gas's velocity
distribution, making it harder to detect; alternatively,
the gas may be distributed over a larger projected area,
the ionization balance may differ from our assumptions,
or Na and Ca may be depleted relative
to their abundances in the Earth's crust.

\end{itemize}

\begin{acknowledgments}

We are grateful to 
Steven Giacalone for sharing information about this object and its interpretation.
We also thank the anonymous referee for a thoughtful review of the manuscript.
J.I.E.-R.\ acknowledges support from the Heising-Simons Foundation 51 Pegasi b Fellowship.
J.N.W.\ acknowledges a grant associated with NEID observing programs from the NN-EXPLORE program (JPL RSA 1719095).

This work is based on observations taken with the NEID instrument on the WIYN 3.5 m telescope at Kitt Peak National Observatory. We thank the NEID Queue Observers and WIYN Observing Associates for their skillful execution of our NEID observations. The authors are honored to be permitted to conduct astronomical research on I'oligam Du'ag (Kitt Peak), a mountain with particular significance to the Tohono O'odham. Kitt Peak is a facility of NSF's NOIRLab, managed by the Association of Universities for Research in Astronomy (AURA). The WIYN telescope is a joint facility of NOIRLab, Indiana University, the University of Wisconsin-Madison, Pennsylvania State University, Purdue University, and Princeton University. NEID was funded by the NASA-NSF Exoplanet Observational Research (NN-EXPLORE) partnership and built by Pennsylvania State University. The NEID archive is operated by the NASA Exoplanet Science Institute at the California Institute of Technology. NN-EXPLORE is managed by the Jet Propulsion Laboratory, California Institute of Technology under contract with the National Aeronautics and Space Administration. 

The authors declare the use of generative AI in the research and writing process. According to the GAIDeT taxonomy (2025), the following tasks were delegated to GAI tools under full human supervision:
code optimization, visualization, text editing,
and proofreading. The GAI tool used was ChatGPT.
Responsibility for the final manuscript lies entirely with the authors. GAI tools are not listed as authors and do not bear responsibility for the final outcomes.

\facilities{WIYN (NEID)}

\software{
\texttt{astropy} \citep{astropy,astropy2,astropy3},
\texttt{dynesty} \citep{Speagle2020},
\texttt{juliet} \citep{Espinoza2019},
\texttt{matplotlib} \citep{matplotlib},
\texttt{numpy} \citep{numpy},
\texttt{pandas} \citep{pandas},
\texttt{radvel} \citep{Fulton2018},
\texttt{scipy} \citep{scipy}.
}

\end{acknowledgments}

\bibliography{sample7}{}
\bibliographystyle{aasjournalv7}

\appendix
\restartappendixnumbering

\section{Rossiter-McLaughlin Model for a Disintegrating Planet}\label{app:rm_model}

\begin{figure}[htb!]
    \centering
    \includegraphics[width=0.5\linewidth]{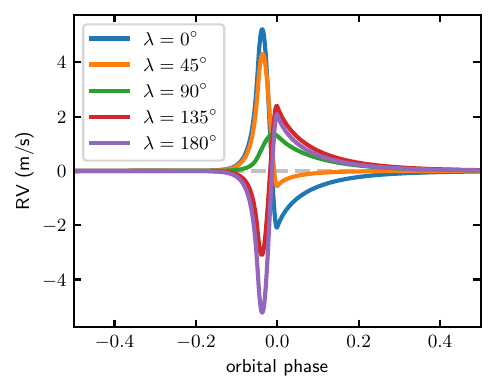}
    \caption{Models for the anomalous RV produced during the transit of the planet. Different colors show different values for the projected stellar obliquity. The rest of the parameters were fixed to the values reported by \citet{Hon2025}. Namely, $v\sin{i_\star}=1.9$ km s$^{-1}$, $P=1.271869$ days, $a/R_\star=6.4$, $b=0.05$, $x_p=-0.97$, $E_f=0.009$, $E_b=0.0088$, $x_f=0.58$, $x_b=3.6$, $\gamma=0.85$. Additionally, we fixed $\sigma_Y=0.1$, $A_{\rm dust}=12$, and the quadratic limb darkening coefficients $u_1=0.74$ and $u_2=0.06$.}
    \label{fig:RM_models}
\end{figure}

We modeled the RM signal using the dust-tail prescription presented by \citet{Hon2025}. 
We define Cartesian coordinates $(X,Y)$ on the sky, in units of the stellar radius $R_\star$, with $X$ parallel to the projected orbital trajectory and  $Y$ perpendicular to it. Near transit, the planet's position
is approximately
\begin{equation}
X_p(t)
=
x_p
+
2\pi
\frac{a}{R_\star}
\phi(t),~~Y_p(t)=b,
\end{equation}
where $\phi(t)$ is the orbital phase relative to the time of minimum light, $a/R_\star$ is the scaled semimajor axis, $b$ is the impact parameter,
and $x_p$ is the projected position of the planet at minimum light, following the notation of \citet{Hon2025}. 
Defining $d = X - X_p(t)$ the longitudinal dust-extinction profile is
\begin{equation}
\Psi(d)=
\left\{
\begin{array}{ll}
E_f \exp[-(d/x_f)^\gamma], & d>0,
\\[5pt]
E_b \exp[-(|d|/x_b)^\gamma], & d\leq0,
\end{array}
\right.
\end{equation}
where $E_f$ and $E_b$ are the amplitudes of the leading and trailing tails, $x_f$ and $x_b$ are their characteristic scale lengths, and $\gamma$ controls the shape of the profile.

The model of \citet{Hon2025} specifies only the distribution along the orbital direction. To calculate the RM anomaly, we extended it to two dimensions by introducing a Gaussian profile perpendicular to the transit chord:
\begin{equation}
\tau(X,Y,t)
=
A_{\rm dust}
\,
\Psi(d)
\,
\exp\left[
-\frac{1}{2}
\left(
\frac{Y-b}{\sigma_Y}
\right)^2
\right],
\end{equation}
where $A_{\rm dust}$ allows the overall opacity to vary between
transits, and $\sigma_Y$ is the tail's vertical width.
We fixed $\sigma_Y=0.1$
because this parameter is
degenerate with $A_{\rm dust}$
and neither parameter is strongly
covariant with $\lambda$.

We adopted a quadratic limb-darkening law and neglected latitudinal differential
rotation. The star's radial-velocity profile is
$v_\star(X,Y)
=
v\sin i_\star
\left(
X\cos\lambda
-
Y\sin\lambda
\right)$,
where $v\sin i_\star$ is the projected stellar rotation velocity and $\lambda$ is the sky-projected stellar obliquity.
The RV anomaly was calculated
as
\begin{equation}
\Delta {\rm RV}(t)
=
-
\frac{
\iint
I(X,Y)
\,
\tau(X,Y,t)
\,
v_\star(X,Y)
\,
dX\,dY
}{
\iint
I(X,Y)
\,
dX\,dY
},
\end{equation}
which is valid for $\tau\ll 1$.
Figure~\ref{fig:RM_models} shows model
RV curves for different values of the sky-projected obliquity. 

\section{Ca\,\textsc{ii} Level Populations}

\restartappendixnumbering

\label{app:ca_population}

The Ca\,\textsc{ii} near-infrared triplet originates from
the metastable \(3d\,{}^{2}\mathrm{D}_{3/2}\) and \(3d\,{}^{2}\mathrm{D}_{5/2}\) states rather than the
ground state. We estimated the populations
of these levels
with a five-level radiative statistical-equilibrium model
including the 
\(4s\,{}^{2}\mathrm{S}_{1/2}\),
\(3d\,{}^{2}\mathrm{D}_{3/2,~5/2}\),
and 
\(4p\,{}^{2}\mathrm{P}^{\circ}_{1/2,~3/2}\) states.
Radiative excitation rates
were calculated
using the
NIST oscillator strengths \citep{NIST_ASD}
and a PHOENIX 
stellar spectrum with \(T_{\mathrm{eff}}=4600~\mathrm{K}\), \(\log g=4.5\), and \([\mathrm{M/H}]=0.0\) \citep{husser_2013},
rescaled to the adopted stellar
effective temperature of 4540~K and
the planet's orbital distance.
We assumed optically thin gas, neglecting collisions and line trapping,
so the resulting populations should
be regarded as approximate.

Solving the steady-state rate equations,
$\dot{n}_i = 0$ with $\sum_i n_i = 1$,
gave 
\[
n\left(3d\,{}^{2}\mathrm{D}_{3/2}\right)=2.46\times10^{-4}
\quad\text{and}\quad
n\left(3d\,{}^{2}\mathrm{D}_{5/2}\right)=4.15\times10^{-4}.
\]
We therefore adopted \(x_l=2.46\times10^{-4}\) for the 8500 and 8664~\AA\ lines
and \(x_l=4.15\times10^{-4}\) for the 8544~\AA\ line.

\section{Transit Timing Variations}
\label{app:TTV}


We measured the individual transit times
of 28 transits that were well covered by TESS, in Sectors 55 and 82.
We started by dividing the light curves into
single-transit windows
and normalizing the data in each window
by the median out-of-transit flux.
The in-transit interval was defined by $-0.1\leq\phi\leq0.4$,
where $\phi$ is the orbital phase.

\begin{figure}
\centering
\includegraphics[width=\textwidth]{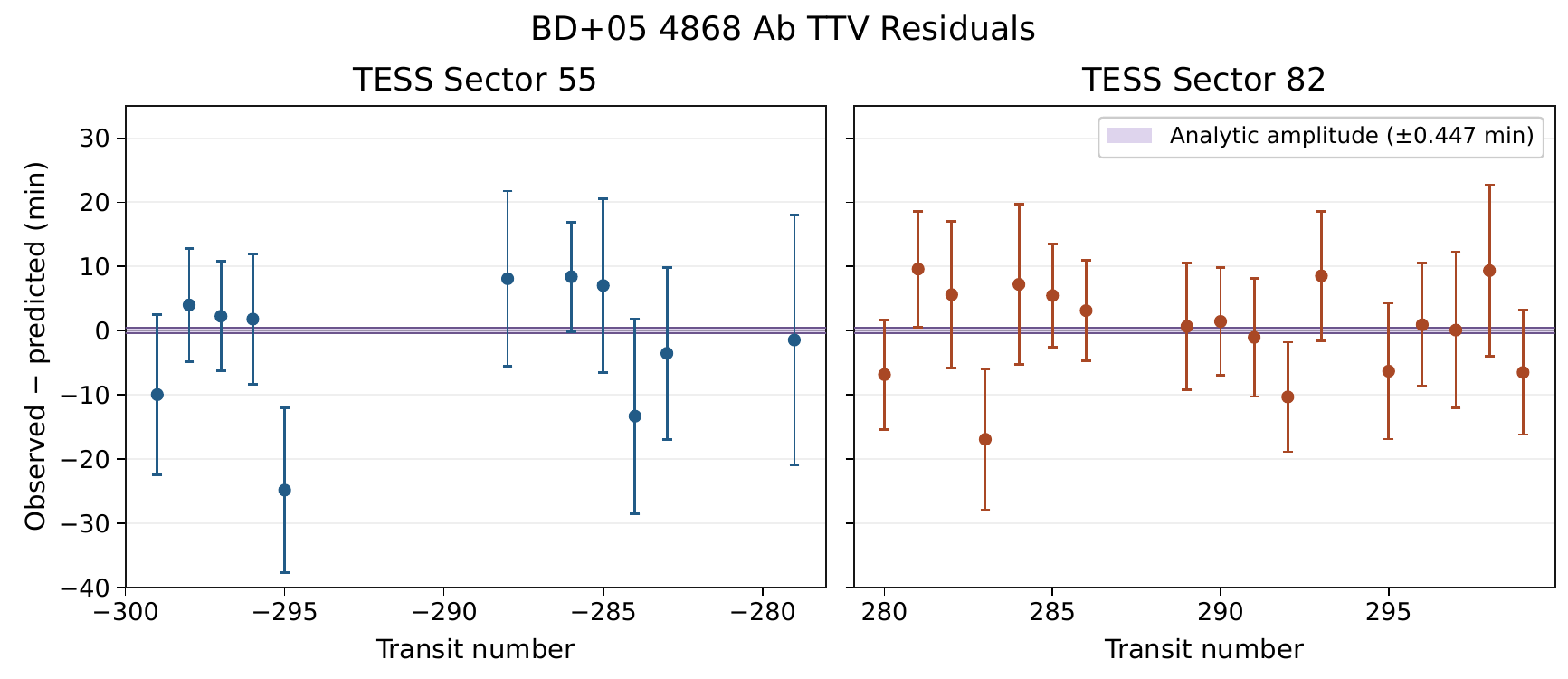}
\caption{Observed-minus-predicted transit times for TESS Sectors~55 and~82. The error bars show the $1\sigma$ timing uncertainties from the parametric bootstrap. The shaded band spans $\pm0.447$~minutes, the predicted peak timing variation using the best-fit RV period and minimum mass and assuming negligible free eccentricity.}
\label{fig:ttv-residuals}
\end{figure}

Measuring transit times was more complicated than usual because of the
changing transit profile, both in overall amplitude and detailed shape.
We decided to fit the data
in each block with the seven-parameter dust-tail model of \cite{Hon2025}, and define the ``transit time'' as
the planetary conjunction
time implied by the best-fit model.
The uncertainties were determined
with a parametric bootstrap method.
For each transit window,
we computed $\sigma_{\rm f}$,
the RMS of the normalized out-of-transit flux.
For each transit window, we generated 1{,}000 synthetic light curves 
by adding independent Gaussian noise to the best-fit transit model, with a standard
deviation equal to the out-of-transit RMS scatter.
We fitted the model to each synthetic light curve, and took the sample standard deviation of the recovered times to be the $1\sigma$ transit-time uncertainty.
Figure~\ref{fig:ttv-residuals} shows
the timing residuals relative to the
best-fit constant-period model. We did not find
any significant departures from periodicity;
the RMS scatter is 8.5~min, and the median timing uncertainty is 10.1 min.

To assess whether we could have detected TTVs from
the 2.6-day planet candidate, we used Equation~(8) of \citet{Lithwick_2012},
which was derived for a pair of low-mass planets orbiting near a mean-motion resonance.
We assumed a resonance index $j=2$ and negligible free eccentricity. 
The predicted TTV amplitude is
\begin{equation}
A_{\rm TTV}\simeq
\frac{P_1}{\pi\,2^{2/3}}\frac{M_2}{M_\star}
\frac{\left|-1.190+2.20\Delta\right|}{|\Delta|},
\end{equation}
where $\Delta=P_2/(2P_1)-1$ is the offset from exact resonance. We adopted $M_\star=0.70\,M_\odot$,
$P_2=2.599$~days, and $M_2 = 5.4\,M_\oplus$ (the RV minimum mass), giving $A_{\rm TTV}=0.45$~min.
To test how sensitive the predicted amplitude is to the companion's orbital period, we varied $P_2$ from 2.589 to 2.609~days, the $5\sigma$ range surrounding
the best-fit RV period. With all other inputs held fixed, the predicted amplitude ranged from 0.38 to 0.55~minutes.
In all cases, the predicted amplitude is
well below the measured timing scatter of 8.5~min.

\end{document}